\documentclass[aps,twocolumn,prl,showpacs,amsmath,amssymb,10pt]{revtex4-2}
\usepackage{graphicx}
\usepackage{scrextend}
\usepackage{manfnt,pifont}
\usepackage[pdftex,colorlinks,urlcolor=blue,citecolor=blue,linkcolor=blue]{hyperref}
\usepackage{url}
\usepackage{lipsum}
\usepackage[normalem]{ulem}
\usepackage{bbm}
\usepackage{booktabs}

\usepackage[outline]{contour}
\usepackage{textgreek}

\usepackage{tikz}
\usetikzlibrary{shapes}

\usepackage{CJK}
\usepackage{enumitem}
\setlist[itemize]{leftmargin=*}

\newcommand\wh\widehat

\makeatletter
\DeclareFontFamily{OMX}{MnSymbolE}{}
\DeclareSymbolFont{MnLargeSymbols}{OMX}{MnSymbolE}{m}{n}
\SetSymbolFont{MnLargeSymbols}{bold}{OMX}{MnSymbolE}{b}{n}
\DeclareFontShape{OMX}{MnSymbolE}{m}{n}{
    <-6>  MnSymbolE5
   <6-7>  MnSymbolE6
   <7-8>  MnSymbolE7
   <8-9>  MnSymbolE8
   <9-10> MnSymbolE9
  <10-12> MnSymbolE10
  <12->   MnSymbolE12
}{}
\DeclareFontShape{OMX}{MnSymbolE}{b}{n}{
    <-6>  MnSymbolE-Bold5
   <6-7>  MnSymbolE-Bold6
   <7-8>  MnSymbolE-Bold7
   <8-9>  MnSymbolE-Bold8
   <9-10> MnSymbolE-Bold9
  <10-12> MnSymbolE-Bold10
  <12->   MnSymbolE-Bold12
}{}

\let\llangle\@undefined
\let\rrangle\@undefined
\DeclareMathDelimiter{\llangle}{\mathopen}
                     {MnLargeSymbols}{'164}{MnLargeSymbols}{'164}
\DeclareMathDelimiter{\rrangle}{\mathclose}
                     {MnLargeSymbols}{'171}{MnLargeSymbols}{'171}
\makeatother

\usepackage{eso-pic}

\usepackage{comment}
\newcommand{\mi}{\mathrm{i}}
\newtheorem{proposition}{Proposition}

\begin{document}

\title{Complete spectrum of the XYZ spin chain from a \texorpdfstring{$Q$}{Q}-system}

\author{Yunfeng Jiang$^{a,b}$}
\thanks{Corresponding author: \href{mailto:jinagyf2008@seu.edu.cn}{jinagyf2008@seu.edu.cn}}

\author{Yi-Chao Liu$^{a}$}

\author{Yuan Miao$^{c}$}

\author{Zi-Xi Tan$^{a}$}

\affiliation{$^a$School of Physics \& Shing-Tung Yau Center, Southeast University, Nanjing 211189, P. R. China}
\affiliation{$^b$Peng Huanwu Center for Fundamental Theory, Hefei, Anhui 230026, China}
\affiliation{$^c$Laboratoire de Physique de l'École Normale Supérieure, ENS, Université PSL, CNRS, Sorbonne Université, Université Paris Cité, Paris, France}

\begin{abstract}
We construct an elliptic \(Q\)-system for the homogeneous periodic spin-\(\tfrac12\) XYZ chain of even length at generic anisotropy. We conjecture that the proposed system yields all and only physical solutions of the Bethe ansatz equations. Numerical checks support this conjecture and reproduce the complete transfer-matrix spectrum. This construction extends the \(Q\)-system approach from the XXX and XXZ chains to the elliptic case and provides a practical method for computing complete finite-size spectra.

\end{abstract}

\maketitle

\noindent{\bf Introduction.} 
The Bethe ansatz represents one of the pinnacles of exact methods for solving quantum integrable models~\cite{Bethe_1931, Baxter_1982, Gaudin_2014}. For models solvable by Bethe ansatz, the eigenstates of the Hamiltonian and of higher conserved charges can be constructed systematically~\cite{Baxter_1982, Gaudin_2014, Korepin1993}. These eigenstates are parametrized by Bethe roots, which satisfy the Bethe ansatz equations (BAE). 
Since physical observables are encoded in the Bethe roots, the solution of the BAEs is of fundamental importance.

For fixed quantum numbers, the BAE typically admit many solutions. A fundamental question is whether these solutions exhaust all eigenstates of the model. This is the completeness problem of the Bethe ansatz, which has been studied since the inception of the method. Early spectral completeness results include the infinite Heisenberg ferromagnet~\cite{BabbittThomas1977}. For finite chains, the literature encompasses combinatorial counting, singular Bethe solutions, and rigorous algebraic and separation of variables approaches (see, e.g., \cite{Kirillov1985Completeness,EsslerKorepinSchoutens1992,TarasovVarchenko1995,KirillovLiskova1997,Baxter2002Completeness,MukhinTarasovVarchenko2009,Hao:2013jqa,MukhinTarasovVarchenko2014,NiccoliTerras2016,Tarasov2018Completeness,GranetJacobsen2020,Chernyak:2020lgw} for a partial list). The problem has multiple levels. In many models, such as the Heisenberg spin chain, the BAE yield too many solutions, some of which are unphysical and do not correspond to eigenstates~\cite{Hao:2013jqa,NepomechieWang2013,NepomechieWang2014} of the Hamiltonian. The challenge is then to identify additional conditions that eliminate these unphysical solutions while retaining only the physical ones. A related issue is whether all solutions can be found efficiently.

Finding all and only physical solutions of the BAE is essential for exact finite-size sums over states. In quantum spin chains and their associated lattice models, the complete spectrum determines partition functions~\cite{JacobsenJiangZhang2019} and spectral form factors~\cite{MartinezAzconaShirChenu2025}, while form factors and overlaps further enable calculations of dynamical response~\cite{Caux2009ABACUS} and post-quench observables~\cite{Caux:2013ra, Caux:2014odo, Caux:2016esd, AlbaCalabrese2016}. Missing physical solutions omit physical contributions, whereas spurious solutions introduce contributions with no physical counterpart. Singular solutions must therefore be retained whenever they represent physical states~\cite{Hao:2013jqa,NepomechieWang2013,NepomechieWang2014}. The importance of complete solution sets extends to broader fields in which the Bethe ansatz is applicable. For example, in integrability in the AdS/CFT correspondence~\cite{Beisert2012Overview}, solutions of the BAE encode information about the operator spectrum of higher-dimensional field theory. In Bethe/gauge duality, Bethe ansatz representations of supersymmetric indices involve sums over admissible solutions~\cite{Benini:2018mlo}, with applications to black hole entropy~\cite{BeniniMilan2020BlackHoles}. These applications motivate a constructive method that systematically produces complete physical solutions and excludes unphysical ones.

Recently, the problem of finding all physical BAE solutions has seen significant progress through the $Q$-system. Initially formulated as an efficient method for the $\mathfrak{gl}_{m|n}$ integrable spin chain~\cite{Kazakov:2007fy, Kazakov:2007na} (in particular, the Heisenberg XXX spin chain as the $\mathfrak{gl}_2$ case), the $Q$-system has the remarkable property of yielding all and only physical BAE solutions~\cite{Marboe:2016yyn}. It has since been generalized to XXZ-type spin chains \cite{Bajnok_2020,Hou:2023jkr}, higher-spin models \cite{Hou:2023ndn,He:2025bep}, and different boundary conditions \cite{Bohm:2022ata,Bajnok_2020,Nepomechie:2019gqt,Jiang:2025dmx}. For the XXX spin chain, the validity of the $Q$-system has been proven~\cite{Marboe:2016yyn,GranetJacobsen2020,Bajnok_2020}. For the XXZ spin chain, numerical tests support the conclusion that it indeed produces all physical solutions~\cite{Bajnok_2020,Hou:2023jkr}. Extending this framework to the XYZ chain is an important open question along this line. Baxter investigated completeness of the eight-vertex Bethe ansatz~\cite{Baxter2002Completeness}, while numerical studies of the periodic even-length XYZ chain support spectral completeness and identify physical singular solutions~\cite{Zhang2024Hypotheses}. A systematic method analogous to the $Q$-system that gives all and only physical solutions in this setting has not been established. The difficulty of such a generalization to the elliptic case is twofold: (i) a general principle for constructing the $Q$-system, especially for models without U(1) symmetry, is lacking; and (ii) the BAE of the XYZ spin chain involve elliptic functions, which are much harder to deal with than polynomials.

In this Letter, we overcome these difficulties and construct the elliptic $Q$-system for the XYZ spin chain of even length at generic anisotropy. To construct the $QQ$-relations, we adopt the strategy of Ref.~\cite{Jiang:2025dmx} by combining Baxter's $TQ$-relation with the fusion relations of the transfer matrix. By requiring all $Q$-functions to be analytic functions of the spectral parameter, we solve for the $Q$-functions. We performed numerical checks up to $L=12$, confirming that the $Q$-system indeed gives the complete and only physical spectrum of the XYZ spin chain. We demonstrate that the $Q$-system with the analyticity condition is equivalent to the Wronskian Bethe equation of the XYZ spin chain. The proof that the Wronskian Bethe equation, and hence the $Q$-system, gives the complete physical solution will be presented in an upcoming work.

\vspace{0.5cm}
\noindent{\bf Model and BAE.}  
We consider the spin-$\frac{1}{2}$ XYZ spin chain of even length $L$ with periodic boundary conditions, described by the Hamiltonian
\begin{align}
H_{\rm XYZ}=\sum_{j=1}^L\left(J_1\sigma_j^x\sigma_{j+1}^x
+J_2\sigma_j^y\sigma_{j+1}^y+J_3\sigma_j^z\sigma_{j+1}^z\right) ,
\label{eq:XYZHamiltonian}
\end{align}
where $\sigma_j^{\alpha}$ ($\alpha=x,y,z$) are Pauli matrices acting on the $j$-th site and the couplings are parametrized by
\begin{align}
J_1=\frac{\theta_4(\eta|\tau)}{\theta_4(0|\tau)},\qquad
J_2=\frac{\theta_3(\eta|\tau)}{\theta_3(0|\tau)},\qquad
J_3=\frac{\theta_2(\eta|\tau)}{\theta_2(0|\tau)},
\end{align}
with $\theta_a(u|\tau)$ the Jacobi $\theta$-functions. Our theta-function conventions, with $\operatorname{Im}\tau>0$, are given in the Supplemental Material. The model can be solved using the generalized algebraic Bethe ansatz, with the elliptic $R$-matrix~\cite{TakhtajanFaddeev1979,Felder:1996xym,Slavnov:2020xxj}
\begin{align}
R_{ab}(u)=R_{ab}(u;\eta,\tau)
=\sum_{\alpha=0}^3 W_\alpha(u)\,\sigma_a^\alpha\otimes\sigma_b^\alpha ,
\end{align}
where $\sigma_a^0=\mathbbm{1}_a$ is the identity matrix and
\begin{align}
W_\alpha(u)=W_\alpha(u;\eta,\tau)
=\theta_1(\eta|\tau)\,
\frac{\theta_{5-\alpha}(u+\tfrac{\eta}{2}|\tau)}
{2\,\theta_{5-\alpha}(\tfrac{\eta}{2}|\tau)}
\end{align}
with $\theta_5\equiv\theta_1$. The monodromy matrix is defined as
\begin{align}
\mathcal{M}_a(u)=R_{a1}(u)\ldots R_{aL}(u),
\end{align}
and the transfer matrix is obtained by taking the trace over the auxiliary space $a$,
\begin{align}
\mathcal{T}(u)=\text{tr}_a\,\mathcal{M}_a(u) .
\end{align}
The goal is to diagonalize the transfer matrix $\mathcal{T}(u)$, which is the generating function of conserved charges. In this work, we are mainly interested in the eigenvalues of $\mathcal{T}(u)$, so we will not discuss the construction of the eigenstates, which can be found in Refs.~\cite{Baxter:1972wg,Slavnov:2020xxj,Felder:1996xym}. To this end, we apply Baxter's $Q$-operator, which satisfies
\begin{align}
[\mathcal{Q}(u),\mathcal{Q}(v)]=[\mathcal{T}(u),\mathcal{Q}(v)]=0 ,
\end{align}
and the $TQ$-relation
\begin{align}
\mathcal{T}(u)\mathcal{Q}(u)
=a(u)\mathcal{Q}(u-\eta)+d(u)\mathcal{Q}(u+\eta) ,
\label{eq:TQ1}
\end{align}
with
\begin{align}\label{eq:definition of a(u) d(u)}
a(u)=\theta_1(u+\eta|\tau)^L ,\quad
d(u)=\theta_1(u|\tau)^L .
\end{align}
The operators $\mathcal{T}$ and $\mathcal{Q}$ can be diagonalized simultaneously; we denote their eigenvalues by $T(u)$ and $Q(u)$, respectively. By construction, the $Q$-function $Q(u)$ satisfies the quasiperiodicity conditions
\begin{equation}
\begin{aligned}
Q(u+1)&=(-1)^{\nu_3}Q(u) ,\\
Q(u+\tau)&=(-1)^{\nu_1}e^{-\pi\mathrm{i}c(u)/2}Q(u),
\end{aligned}
\label{eq:periodQ}
\end{equation}
with $c(u)=L(2u+\eta+\tau)$ and $\nu_a=0,1$, $a\in\{1,3\}$. Physically, $(-1)^{\nu_1}$ and $(-1)^{\nu_3}$ are eigenvalues of the $\mathbb{Z}_2\times\mathbb{Z}_2$ symmetry (with even length $L$) of the Hamiltonian \eqref{eq:XYZHamiltonian} generated by $\prod_n\sigma^x_n$ and $\prod_n\sigma^z_n$, respectively. Due to this symmetry, the Hilbert space is divided into four sectors. The physical spectrum contains $2^L$ eigenvalues counted with multiplicity, with $2^{L-2}$ states in each symmetry sector. The function $Q(u)$ can be parametrized by a set of Bethe roots $\{u_1,\ldots,u_M\}$ as
\begin{align}
Q(u)=e^{\pi\mathrm{i}(M+\nu_3)u}\prod_{j=1}^M\theta_1(u-u_j|\tau),
\quad M=L/2,
\label{eq:Q-product}
\end{align}
with an overall normalization fixed. For the exponential prefactor in \eqref{eq:Q-product}, the root representatives obey the sum rule~\cite{Slavnov:2020xxj}
\begin{equation}
\sum_{j=1}^{M}u_j
=-\frac{M\eta}{2}+\frac{M+\nu_1}{2}
-\frac{M+\nu_3}{2}\tau\pmod{\mathbb Z},
\label{eq:root-sum}
\end{equation}
which follows from \eqref{eq:periodQ}. The congruence is modulo $\mathbb Z$ with this prefactor fixed; a shift of an individual root by $\tau$ changes the product by a factor depending on $u$. The transfer-matrix eigenvalue is then obtained from
\begin{align}
\label{eq:TQeigen}
T(u;\{u_j\})=a(u)\frac{Q(u-\eta)}{Q(u)}
+d(u)\frac{Q(u+\eta)}{Q(u)} .
\end{align}
It satisfies the sector-independent quasiperiodicity conditions
\begin{equation}
\begin{aligned}
T(u+1)&=T(u),\\
T(u+\tau)&=e^{-\pi\mathrm{i}L(2u+\eta+\tau)}T(u)
=e^{-\pi\mathrm{i}c(u)}T(u).
\end{aligned}
\label{eq:periodT}
\end{equation}
For regular configurations with simple roots, analyticity of $T(u)$ requires cancellation of the apparent poles in \eqref{eq:TQeigen}, giving the BAE
\begin{align}
\label{eq:BAE}
e^{-2\pi\mathrm{i}(M+\nu_3)\eta}\frac{a(u_j)}{d(u_j)}
=\prod_{\substack{k=1\\ k\ne j}}^M
\frac{\theta_1(u_j-u_k+\eta|\tau)}
{\theta_1(u_j-u_k-\eta|\tau)},
\end{align}
for $j=1,2,\ldots,M$. Singular configurations are treated through the undivided $TQ$-relation, with higher-order cancellation conditions when roots coincide.

\vspace{0.5cm}
\noindent{\bf The $Q$-system.} 
The $Q$-system consists of a set of $Q$-functions $Q_{a,b}$ that satisfy the $QQ$-relations together with prescribed analytic properties. In the original construction, the $Q$-functions are defined on a Young diagram. It was later pointed out that, to find solutions of the BAE, one can focus on a smaller set of $Q$-functions; this is called the \emph{minimal} $Q$-system~\cite{GranetJacobsen2020,Bajnok_2020}. We propose that the $QQ$-relations for the minimal $Q$-system of the XYZ spin chain take the same form as those of the XXX and XXZ models:
\begin{equation}
\begin{aligned}
&Q_{1,n}=Q_{1,n-1}^+ - Q_{1,n-1}^-,\quad (n=1,2),\\
&Q_{1,0}Q_{0,1}=Q_{1,1}^+Q_{0,0}^- - Q_{1,1}^-Q_{0,0}^+,\\
&Q_{1,1}Q_{0,2}=Q_{1,2}^+ Q_{0,1}^- - Q_{1,2}^- Q_{0,1}^+,
\end{aligned}
\label{eq:Qsystem}
\end{equation}
where we adopt the convention $Q_{a,b}^\pm(u)=Q_{a,b}(u\pm\tfrac{\eta}{2})$. Here, $Q_{0,0}(u)$ is fixed, and $Q_{1,0}(u)$ is Baxter's $Q$-function; for the XYZ chain it is defined in \eqref{eq:Q-product}. For the three types of spin chains, the $Q$-functions $Q_{0,0}(u)$ are\footnote{Our method also works in the presence of inhomogeneities in the transfer matrices, which we omit for the sake of clarity.}
\begin{equation}
Q_{0,0}(u) =
\begin{cases}
  (u+\tfrac{\eta}{2})^L, & \quad\text{XXX},\\
  \sinh(u+\tfrac{\eta}{2})^L,   & \quad\text{XXZ},\\
  \theta_1(u+\tfrac{\eta}{2}|\tau)^L,  & \quad\text{XYZ},
\end{cases}
\label{eq:Q00}
\end{equation}
and
\begin{align}
Q_{1,0}(u) \propto
\begin{cases}
  \prod_{j=1}^M(u-u_j), & \text{XXX},\\
  \prod_{j=1}^M\sinh(u-u_j),   & \text{XXZ},\\
  e^{\pi\mathrm{i}(M+\nu_3)u}\prod_{j=1}^M\theta_1(u-u_j|\tau), & \text{XYZ}.
\end{cases}
\label{eq:Q01}
\end{align}
For the XXX and XXZ cases, $M$ is the number of roots in the chosen sector; for XYZ, $M=L/2$. With the conventions in \eqref{eq:Q00} and \eqref{eq:Q01}, we further require that all $Q_{a,b}(u)$ with $a=0,1$ and $b=0,1,2$ are \emph{analytic} functions of $u$. This requirement imposes nontrivial constraints on $\{u_j\}$ and can be used to solve for the Bethe roots.

The $Q$-system \eqref{eq:Qsystem} is derived by combining the $TQ$-relation with the fusion relation between transfer matrices. The $TQ$-relation is given in \eqref{eq:TQ1}, while the fusion relation between transfer matrices was derived in Refs.~\cite{Krichever:1996qd,Wiegmann:1997zg} and reads
\begin{align}
\label{eq:fusion}
T_{\frac{1}{2}}^{[\pm(2s+1)]}T_s=T_0^{[\pm(2s+2)]}T_{s-\frac{1}{2}}^{\mp}+T_0^{[\pm 2s]}T_{s+\frac{1}{2}}^{\pm},
\end{align}
where $f^{[\pm m]}\equiv f(u\pm\frac{m\eta}{2})$ and $T_s(u)$ denotes an eigenvalue of the transfer matrix with a fused spin-$s$ auxiliary space. Thus $T(u)=T_{\frac12}(u)$. We further define $T_0(u)=Q_{0,0}(u)$. The derivation of the $Q$-system from the $TQ$ and fusion relations is the same as in Ref.~\cite{Jiang:2025dmx} and will not be repeated here. In particular, we have the following identifications:
\begin{equation}
\begin{split}
&Q_{0,1}=T_{\frac{1}{2}}-\left(T_0^+ + T_0^- \right),\\
&Q_{0,2}=T_1-2\left(T_{\frac{1}{2}}^+ +T_{\frac{1}{2}}^-\right)+\left(T_0^{[2]}+T_0^{[-2]}+3T_0\right).
\end{split}
\end{equation}
These identities make the minimal $Q$-system equivalent to the $TQ$-relation and the spin-1 fusion relation, with $Q$, $T_{\frac12}$, and $T_1$ being entire functions of the spectral parameter $u$. We conjecture that these conditions select all and only physical solutions for generic even-length XYZ chains.

\vspace{0.5cm}
\noindent{\bf Solving the $Q$-system.} 
Since the $Q$-system is equivalent to the $TQ$-relation and fusion, we can first solve the $TQ$-relation and then eliminate the unphysical solutions by requiring the corresponding $T_1$ to be an entire function. To implement the analyticity of the $T$- and $Q$-functions, we expand them in a suitable finite analytic basis. This replaces the equations for the Bethe roots by equations for expansion coefficients. The essential ingredients are the choice of basis and a rule for expanding products in a common basis.

For the XXX chain, we use monomials $u^k$ as a basis, so that the $Q$-functions are polynomials in $u$. For the XXZ chain, the corresponding choice is $e^{\pm ku}$, so that the $Q$-functions are Laurent polynomials in $e^u$. For the XYZ chain, we write
\begin{align}
Q(u)&=\sum_{k=0}^{M-1}c_k q_k(u),
\label{eq:expandQ01}\\
T_{\frac12}(u)&=\sum_{j=0}^{L-1}t_j f_j(u),
\label{eq:expandT}
\end{align}
where a convenient choice of basis is
\begin{equation}
\begin{aligned}
q_k(u)&=e^{\pi\mathrm{i}(\nu_3+2k)u}\theta_3(Mu+x_k\mid M\tau),\\
f_j(u)&=e^{\pi\mathrm{i}(L+2j)u}\theta_3(Lu+y_j\mid L\tau),\\
x_k&=k\tau+\tfrac12(M\eta+\nu_1+\nu_3\tau),\\
y_j&=(M+j)\tau+M\eta.
\end{aligned}
\label{eq:qXYZ}
\end{equation}
These bases enforce analyticity and the required quasiperiodicities \eqref{eq:periodQ} and \eqref{eq:periodT} by construction. The unknowns are $c_k$ and $t_j$, with one overall normalization of $Q$ fixed.

To obtain equations for these coefficients, all terms of the $TQ$-relation must be expanded in the same basis. For the XXX and XXZ chains, this follows directly from multiplication of monomials or exponential functions. The analogous step for the XYZ chain is supplied by the identity
\begin{equation}
\begin{split}
&\theta_3(2Mu+b\mid 2M\tau)\theta_3(Mu+a\mid M\tau)\\
&\quad=\sum_{r=0}^{2}e^{\pi\mathrm{i}Mr^2\tau+2\pi\mathrm{i}ra}
\theta_3(b-2a-2Mr\tau\mid 6M\tau)\\
&\qquad\times e^{2\pi\mathrm{i}Mr u}
\theta_3(3Mu+a+b+Mr\tau\mid 3M\tau),
\end{split}
\label{eq:productformula}
\end{equation}
valid for arbitrary complex shifts $a$ and $b$. This identity expresses each product as a finite sum of degree-$3M$ theta functions with explicit coefficients independent of $u$. Including the exponential prefactors and identifying equivalent characteristics through quasi-periodicity brings every term of the $TQ$-relation into a common $3M$-dimensional basis.

Linear independence of the basis functions then gives the bilinear equations
\begin{equation}\label{eq:bilinear-TQ}
\sum_{k=0}^{M-1}\sum_{j=0}^{2M-1}
\mathbf{A}_{\ell;kj}c_k t_j
-\sum_{k=0}^{M-1}\mathbf{B}_{\ell;k}c_k=0,
\end{equation}
for $\ell=0,\ldots,3M-1$. The arrays $\mathbf{A}$ and $\mathbf{B}$ are determined explicitly from the product identity and the known functions $a(u)$ and $d(u)$. They depend only on the chain parameters and the symmetry sector and can be computed before solving for the expansion coefficients. Their detailed expressions and the derivation are given in the Supplemental Material.

Thus, all three classes of spin chains admit a finite bilinear formulation, with the model dependence encoded in the basis functions and their product coefficients. Solving this system determines analytic candidate transfer-matrix eigenvalues and $Q$-functions simultaneously. We next impose analyticity of the spin-1 fused transfer matrix to distinguish physical solutions from spurious candidates.

\vspace{0.3cm}
\noindent\textit{Implementing fusion.}
The spin-1 relation can be written as
\begin{equation}
    T_0T_1 = T_{\frac12}^{+}T_{\frac12}^{-}-T_0^{[2]}T_0^{[-2]}.
\label{eq:spin1-fusion}
\end{equation}
For each candidate $T_{\frac12}$, we expand $T_1$ in the $L$-dimensional basis $f_j$ \eqref{eq:qXYZ} with unknown coefficients $\{d_j\}$. To obtain a set of equations for $\{d_j\}$, we expand both sides in the same basis function and compare the coefficients. Alternatively, we can pick $L+1$ generic values of $u$ and evaluate both sides. We then solve for $\{d_j\}$. For physical Bethe roots, a unique solution can be found, whereas for unphysical Bethe roots such a solution does not exist. In this way, we screen the unphysical solutions.

\vspace{0.3cm}
\noindent\textit{Numerical checks.}
As a test of our method, we solve the $Q$-system numerically for $\eta=\sqrt{2}$ and $\tau= \mathrm{i}$. Table~\ref{tab:all-sector-counts} summarizes the results for $L=6,8,10,12$, summed over all four symmetry sectors. After fusion filtering, the numbers equal $2^L$; the retained eigenvalues agree with direct diagonalization of the transfer matrix. Sector counts are given in the Supplemental Material. These finite-size checks support the completeness of the $Q$-system.
\begin{table}[htbp]
  \centering
  \begin{tabular}{cccc}
    \toprule
    $L$ & $\mathcal{N}_{\text{TQ}}$  & $\mathcal{N}_{\text{unphys}}$ & $2^L$ \\
    \midrule
    6  & 64     & 0  & 64   \\
    8  & 257   & 1  & 256  \\
    10 & 1031  & 7  & 1024 \\
    12 & 4110  & 14 & 4096 \\
    \bottomrule
  \end{tabular}
  \caption{Numerical solution counts at $\eta=\sqrt{2}$, $\tau= \mathrm{i}
  $, summed over the four $(\nu_1,\nu_3)$ sectors. $\mathcal{N}_{\text{TQ}}$ and $\mathcal{N}_{\text{unphys}}$ are the number of solutions of the $TQ$-relations and the number of unphysical solutions.}
  \label{tab:all-sector-counts}
\end{table}

In our numerical tests, the first unphysical solutions occur at $L=8$. All unphysical solutions found contain the exact pair $\{0,-\eta\}$, i.e., they are singular solutions. Physical singular solutions also occur, as previously observed for the XYZ chain~\cite{Zhang2024Hypotheses}; the fusion condition distinguishes them from spurious candidates.

\vspace{0.3cm}
\noindent\textit{Finding Bethe roots.}
The resulting $Q$-functions are entire and quasi-periodic. Their zero sets repeat on $\mathbb{Z}+\tau\mathbb{Z}$, with $M=L/2$ zeros counting multiplicity in a fundamental parallelogram. In the fundamental parallelogram, we use Newton iteration from a grid to locate the roots.

\vspace{0.5cm}
\noindent{\bf On completeness.}
The numerical results support the conjecture that the $Q$-system gives all and only physical solutions of the BAE. For rational chains, a rigorous route to completeness is provided by the Wronskian formulation. The $TQ$-relation is a second-order difference equation, and one seeks a second, linearly independent solution $P$ in a prescribed analytic class~\cite{PronkoStroganov1999}. For the spin-$\frac{1}{2}$ XXX chain, polynomiality conditions in the companion solution characterize physical Bethe solutions~\cite{GranetJacobsen2020}, while the Wronskian formulation yields the expected number of physical solutions~\cite{MukhinTarasovVarchenko2009,Tarasov2018Completeness,Chernyak:2020lgw}. For rational $\mathfrak{gl}_N$ chains and the $\mathfrak{gl}_{m|n}$ generalizations in the defining representation, completeness is established through the correspondence between the Bethe algebra and the algebra of Wronskian solutions~\cite{MukhinTarasovVarchenko2014,Chernyak:2020lgw}. For the XYZ chain, the analogous starting point is the equivalence between the analytic $Q$-system and the existence of an entire companion $P$ in the class specified in the Supplemental Material, satisfying
\begin{align}
T_0(u)=P^+Q^- -P^-Q^+.
\end{align}
This analytic equivalence is established in the Supplemental Material. The remaining steps are to demonstrate each sector contains exactly $2^{L-2}$ solutions, counted with algebraic multiplicity, and to show that these solutions coincide with the physical transfer-matrix spectrum. A detailed proof of these steps will be presented in a companion paper.

\vspace{0.5cm}
\noindent{\bf Discussion.}
We have constructed an elliptic $Q$-system conjectured to give all and only physical solutions of the BAE of the periodic even-length XYZ spin chain. Our approach provides a practical method for computing complete finite-size spectra and allows us to check completeness up to $L=12$ on a laptop. This work represents a highly nontrivial generalization of the $Q$-system approach to the elliptic case and unifies the $Q$-systems for the XXX, XXZ, and XYZ chains within the same framework.

There are a few natural extensions, which require additional input. First, here we focus only on the case of even length. For odd length, alternative $TQ$-representations are available~\cite{Fabricius:2004at,Cao:2013gug,NiccoliTerras2016}, but their analytic constraints must be incorporated separately. A second interesting case is the XYZ analogue of the ``root-of-unity'' situation. Namely, at commensurate anisotropies, such as $\eta=p/r$ with coprime integers $p,r$, complete strings and degenerate eigenspaces require additional input~\cite{Deguchi2002MissingEigenvectors,Fabricius:2006ks,Baxter:2004xv}. Complete-string parameters can remain undetermined by the present constraints. Related issues and supplementary equations were studied for the root-of-unity XXZ chain~\cite{FabriciusMcCoy2001Incomplete,FabriciusMcCoy2001Completing,Miao:2020irt,Hou:2023jkr}. These cases lie outside the generic even-length setting considered here.

More broadly, extending the finite-basis construction to other elliptic spectral problems, including integrable deformations in AdS/CFT~\cite{deLeeuw:2021ufg,Hoare:2023zti,Hoare:2025rtl} and Bethe-ansatz formulas for supersymmetric indices~\cite{Benini:2018mlo}, requires the corresponding functional relations and admissibility conditions.

\vspace{0.3cm}

\noindent{\bf Acknowledgments.} 
We are grateful to Rafael Nepomechie for his interest and for the helpful discussions. 
The work of Y.J. is supported by the National Natural Science Foundation of China through Grant No.~12575073.
Y.M. has received support under the Major Research Program of PSL Research University ``Statistical Physics and Mathematics'' launched by PSL Research University and implemented by ANR with the references ANR-10-IDEX-0001. We acknowledge the use of OpenAI language models to assist with proofreading and numerical-code development. The authors reviewed the resulting text and code and take responsibility for the manuscript and reported results. The authors of this paper are ordered alphabetically.





\bibliographystyle{utphys}
\bibliography{reference}

\clearpage
\onecolumngrid
\setcounter{secnumdepth}{3}
\setcounter{section}{0}
\setcounter{subsection}{0}
\setcounter{equation}{0}
\setcounter{table}{0}
\setcounter{figure}{0}
\numberwithin{equation}{section}
\renewcommand{\theequation}{S\arabic{section}.\arabic{equation}}
\renewcommand{\thetable}{S\Roman{table}}
\renewcommand{\thefigure}{S\arabic{figure}}
\renewcommand{\theHequation}{supp.\arabic{section}.\arabic{equation}}
\renewcommand{\theHtable}{supp.\arabic{table}}
\renewcommand{\theHfigure}{supp.\arabic{figure}}
\makeatletter
\ltx@footnote@pop
\makeatother
\setcounter{footnote}{0}
\renewcommand{\theHfootnote}{supp.\arabic{footnote}}
\pdfbookmark[0]{Supplemental Material}{supplement}
\begin{center}
\large\bfseries
Supplemental Material: Complete spectrum of the XYZ spin chain from a $Q$-system
\end{center}
\medskip

\section{Jacobi \texorpdfstring{$\theta$}{theta}-functions}
In this section, we give the definition of Jacobi $\theta$-functions used in the main text. We adopt the notation in \cite{Kharchev:2015}.  The four Jacobi $\theta$-functions are defined as
\begin{subequations}
    \begin{align}
        \theta_1(u|\tau) &= -\mi \sum_{k \in \mathbb{Z}} (-1)^k q^{(k+\frac{1}{2})^2} e^{\pi \mi (2k+1) u}. \\
        \theta_2(u|\tau) &= \sum_{k \in \mathbb{Z}} q^{(k+\frac{1}{2})^2} e^{\pi \mi (2k+1) u}. \\
        \theta_3(u|\tau) &= \sum_{k \in \mathbb{Z}} q^{k^2} e^{2\pi \mi k u}. \label{eq:definition_of_theta3}\\
        \theta_4(u|\tau) &= \sum_{k \in \mathbb{Z}}(-1)^k q^{k^2} e^{2\pi \mi k u},
    \end{align}
\label{eq:EFbasic}
\end{subequations}
where \(\tau \in \mathbb{C}, \ \mathrm{Im} \, \tau > 0\) and $q := e^{\mathrm{i} \pi \tau}$.

The $\theta$-functions are quasi-periodic under $u\rightarrow u+1$ and $u\rightarrow u+\tau$. For $\theta_1$ and $\theta_3$, we have
\begin{subequations}
    \begin{alignat}{2}
    &\theta_1(u + 1|\tau) = - \theta_1(u|\tau), \quad &&\theta_1(u + \tau|\tau) = -e^{-\pi \mathrm{i} (2u+\tau)}\theta_1(u|\tau), \\
    &\theta_3(u + 1|\tau) = \theta_3(u|\tau), \quad &&\theta_3(u + \tau|\tau) = e^{-\pi \mathrm{i} (2u+\tau)}\theta_3(u|\tau). \label{eq:periodicity_of_theta3}
    \end{alignat}
\end{subequations}
In addition, there is a half-quasi-periodicity that transforms one $\theta$-function to another, 
\begin{subequations}
    \begin{alignat}{2}
        &\theta_1 \big(u + \tfrac{1}{2}| \tau \big) = \theta_2(u| \tau), \quad &&\theta_1 \big(u + \tfrac{\tau}{2} | \tau \big) = \mathrm{i} e^{-\pi \mathrm{i} (u+\frac{\tau}{4})}\theta_4(u| \tau), \\
        &\theta_3 \big(u + \tfrac{1}{2}| \tau \big) = \theta_4(u| \tau), \quad &&\theta_3 \big(u + \tfrac{\tau}{2} | \tau \big) = e^{-\pi \mathrm{i} (u+\tfrac{\tau}{4})}\theta_2(u| \tau).
    \end{alignat}
    \label{eq:half_periodicity}
\end{subequations}

\section{Expansion of \texorpdfstring{$T$}{T}- and \texorpdfstring{$Q$}{Q}-functions}
\label{section: expansion}
In this section, we prove the finite basis expansion of $T$ and $Q$-functions, cf. Eqs.~\eqref{eq:expandQ01}--\eqref{eq:qXYZ} in the main text.\par

The finite expansions of $T_0(u)$, $T_{1/2}(u)$, and $Q(u)$ follow from the standard dimension theorem for theta functions of fixed degree~\cite{mumford1983tata,dolgachev2012lectures}. For fixed quasi-periodicity conditions, the space of degree-$N$ theta functions is $N$-dimensional and admits a basis of translated theta functions with characteristics. After removing the appropriate exponential prefactors, $T_0$ and $T_{\frac12}$ belong to degree-$L$ theta spaces, whereas $Q$ belongs to a degree-$M$ theta space. Therefore, their expansions contain $L$, $L$, and $M$ independent basis functions, respectively.


We take the expansion of $T_0(u)$ as an example. The definition of $T_0(u)$ and the quasi-periodicity conditions are
\begin{subequations}
    \begin{align}
     &T_0(u)=\theta_1 \big( u+\tfrac{\eta}{2}|\tau \big)^L\;,\\
     &T_0(u+1)=e^{i \pi L} T_0(u)\;,\\
    &T_0(u+\tau)=e^{-\mathrm{i} \pi L(2u+\eta+\tau)}T_0(u) \; .
\end{align}\label{eq:periodicity_of_T0}
\end{subequations}
We define $G_0(u)=e^{-\pi \mathrm{i} L u}T_0(u)$. Direct substitution gives 
\begin{equation}\label{eq:quasi-periodicity_conditions_of_G0}
   G_0(u+1)=G_0(u),\quad
G_0(u+\tau)=e^{-2\pi \mathrm{i}Lu-\pi \mathrm{i}L\eta-2\pi \mathrm{i}L\tau} \, G_0(u)\;. 
\end{equation}
Since \(G_0\) is an entire periodic function with periodicity 1, it admits a Fourier expansion:
\begin{equation}\label{eq:Fourier expansion of G0}
    G_0(u)=\sum_{j\in\mathbb Z}\alpha_j \, e^{2\pi\mathrm{i} ju} \; ,\qquad
T_0(u)=e^{\pi \mathrm{i}Lu}\sum_{j\in\mathbb Z}\alpha_j \, e^{2\pi \mathrm{i}ju}\;.
\end{equation}
Here, the coefficients \(\alpha_j\) are independent of \(u\). 

The quasi-periodicity of $u\to u+\tau$ then implies that
\begin{equation}\label{eq:coefficients}
\alpha_{j+L}=\alpha_j\, e^{2\pi \mathrm{i}\tau(L+j)+\pi \mathrm{i}L\eta}\,.
\end{equation}
Thus, all Fourier coefficients are determined by the \(L\) coefficients \(\alpha_0,\ldots,\alpha_{L-1}\).

Consequently, regrouping the Fourier series leads to the following expansion of $T_0(u)$ in terms of $\theta_3$ functions
\begin{equation}
    T_0(u)=\sum_{m=0}^{L-1}\alpha_m\cdot e^{\pi \mathrm{i} u(L+2m)}\cdot\theta_3\left(Lu + (M+m)\tau+M\eta | L\tau\right)\;.
\end{equation}
Similar expressions of $Q(u)$ and $T_{1/2}(u)$ are obtained in the same manner,
\begin{equation}
    \begin{aligned}
        &Q(u)=\sum_{k=0}^{M-1} c_k \cdot e^{\pi \mathrm{i} u(\nu_3+2k)}\cdot\theta_3\left(Mu+k\tau+\frac{M\eta+\nu_1+\nu_3\tau}{2}\ \Big|M\tau\right)\;,\\
        &T_\frac{1}{2}(u)=\sum_{j=0}^{L-1}t_j\cdot e^{\pi \mathrm{i} u(L+2j)}\cdot\theta_3\left(Lu + (M+j)\tau+M\eta | L\tau\right)\;.
    \end{aligned}
\end{equation}

\section{Proof of product formula}
In this section, we prove the product formula Eq. (24) in the main text. We formulate it as the following Proposition.
\begin{proposition}
    For $n\in\mathbb{N}_+$ and arbitrary $a,b\in\mathbb{C}$, we have
    \begin{equation}\label{eq:theta_3_product_formula}
        \theta_3(2nu+b|2n\tau) \, \theta_3(nu+a|n\tau)=\sum_{r=0}^2e^{\pi\mathrm{i}nr^2\tau+2\pi\mathrm{i}ra}\theta_3(b-2a-2nr\tau|6n\tau)\,{e^{2\pi\mathrm{i}nru}\theta_3(3nu+a+b+nr\tau|3n\tau)}\;.
    \end{equation}
\end{proposition}

\par\noindent\textit{Proof.}\enspace
Expanding both factors on the left-hand side of \eqref{eq:theta_3_product_formula} according to the definition \eqref{eq:definition_of_theta3} in terms of Fourier indices \(m\) and \(\ell\), we have
\begin{align}\label{eq:lhs_of_product_formula}
\theta_3(2nu+b\,|\,2n\tau)\,
 \theta_3(nu+a\,|\,n\tau)
=
\sum_{m,\ell\in\mathbb{Z}}
\exp\Big\{
\pi \mathrm{i} n\tau(2m^2+\ell^2)
+
2\pi \mathrm{i}\big[
n(2m+\ell)u+mb+\ell a
\big]
\Big\} \; .
\end{align}

Given \((m,\ell)\in\mathbb{Z}^2\), write \(2m+\ell=3k+r\), where \(k\in\mathbb{Z}\) and \(r = (2m+\ell) \, \mathrm{mod} \, 3 \, \in\{0,1,2\}\) are the unique quotient and remainder, and set \(j=m-k\). This defines a bijection from \(\mathbb{Z}^2\) to \(\{0,1,2\}\times\mathbb{Z}^2\), with inverse
\begin{equation}
(r,j,k)\longmapsto (m,\ell)=(j+k,\,k+r-2j) \; .
\end{equation}
Thus each pair \((m,\ell)\) is counted exactly once, and the reparametrization introduces no additional numerical factor.

We now transform the three parts of the exponent separately. The \(u\)-dependent and linear terms become
\begin{align}
n(2m+\ell)u
&=3nku+nru \; ,
\\
mb+\ell a
&=j(b-2a)+k(a+b)+ra \; .
\end{align}

The quadratic form becomes
\begin{equation}\label{eq:quadratic_form}
\begin{split}
2nm^2+n\ell^2
&=
6nj^2-4nrj+3nk^2+2nrk+nr^2
\\
&=
6n\left(j-\frac{r}{3}\right)^2
+3nk^2+2nrk+\frac{nr^2}{3} \; .
\end{split}
\end{equation}
The first line of \eqref{eq:quadratic_form} makes it easy to recognize ordinary theta-functions with integer summation indices. Therefore, we regroup the exponents in \eqref{eq:lhs_of_product_formula} in the following way,
\begin{align}
E_j&=\pi \mathrm{i} \, (6n\tau)j^2+
2\pi \mathrm{i}  \, j\left(b-2a-2nr\tau\right) \; ,
\\
E_k&=\pi \mathrm{i} \, (3n\tau)k^2+
2\pi \mathrm{i} \, k\left(3nu+a+b+nr\tau\right) \; ,
\\
E_r&=\pi \mathrm{i} \, nr^2\tau+2\pi \mathrm{i} ra+2\pi \mathrm{i} \, n r u \; ,
\end{align}
which leads to the following factorization of \eqref{eq:lhs_of_product_formula}
\begin{align}\label{eq:theta3_product}
\theta_3(2nu+b\,|\,2n\tau)\,
 \theta_3(nu+a\,|\,n\tau)
=
\sum_{r=0}^{2}
e^{E_r} 
\left(
\sum_{j\in\mathbb{Z}}
e^{E_j}
\right)
\left(
\sum_{k\in\mathbb{Z}}
e^{E_k}
\right) \; .
\end{align}

Using \eqref{eq:definition_of_theta3}, the two sums of exponentials are precisely the theta series, 
\begin{align}
\sum_{j\in\mathbb{Z}}e^{E_j}
&=
\theta_3\left(
b-2a-2nr\tau\,\middle|\,6n\tau
\right) \; ,
\\
\sum_{k\in\mathbb{Z}}e^{E_k}
&=
\theta_3\left(
3nu+a+b+nr\tau\,\middle|\,3n\tau
\right) \; .
\end{align}
We arrive at \eqref{eq:theta_3_product_formula} after substituting the above expressions.

\hfill$\square$

\section{Linear independence and explicit coefficients}

In this section, we prove linear independence of the theta basis and derive the explicit expressions of arrays \(\mathbf{A}_{\ell;kj}\) and \(\mathbf{B}_{\ell;k}\) of Eq. (\ref{eq:bilinear-TQ}) in the main text.

Following Section \ref{section: expansion}, we can expand the following functions in terms of $\theta$-functions
\begin{equation}\label{eq:definition of Q,T,d,a}
\begin{aligned}
Q(u)&=\sum_{k=0}^{M-1}c_kq_k(u),
&
T_{1/2}(u)&=\sum_{j=0}^{L-1}t_jf_j^{(1)}(u),\\
d(u)&=\sum_{j=0}^{L-1}\alpha_j^{(0)}f_j^{(0)}(u),
&
a(u)&=\sum_{j=0}^{L-1}\alpha_j^{(2)}f_j^{(2)}(u),
\end{aligned}
\end{equation}
where \(c_k,t_j\) are unknown coefficients and \(\alpha_j^{(0)},\alpha_j^{(2)}\) will be given in \eqref{eq:alpha j (t)}. $q_k(u)$ and $f_j^{(t)}$ read
\begin{equation}
\begin{aligned}
&q_k(u)=e^{\pi \mi(\nu_3+2k)u}
\theta_3(Mu+x_k\mid M\tau) \; ,\quad 
x_k=k\tau+\frac{M\eta+\nu_1+\nu_3\tau}{2} \; ,
\\
&f_j^{(t)}(u)=e^{\pi \mi (L+2j)u}
\theta_3(Lu+y_j^{(t)}\mid L\tau) \; ,\quad
y_j^{(t)}=(M+j)\tau+tM\eta \; ,
\end{aligned}
\end{equation}
The label \(t=0,1,2\) distinguishes the bases of \(d\), \(T_{1/2}\), and \(a\), respectively. In particular, \(f_j \equiv f_j^{(1)}\) in the main text.

In the following, we prove that the basis functions $q_k(u)$ for $k = 0, \dots , M-1$ are linearly independent. According to the definition of $\theta_3(u|\tau)$, the series expansion of $q_k(u)$ is
\begin{equation}
    q_k(u) = e^{\pi \mi (\nu_3 + 2k) u} \sum_{l \in \mathbb{Z}} q^{M l^2} e^{2\pi \mi l x_k} e^{2\pi \mi l M u}.
\end{equation}
Suppose that for certain $\lambda_k \in \mathbb{C}$, there is 
\begin{equation*}
    \sum_{k = 0}^{M-1} \lambda_k q_k(u) = 0.
\end{equation*}
Since \(\text{Im}\tau>0\), the Fourier series converges absolutely and uniformly on \([0,1]\), so termwise integration is justified. Multiplying the equation by $e^{-\pi \mi \nu_3 u -2\pi \mi j u}$ for $j = 0,\dots,M-1$, and integrating $u$ over a real period $u \in [0,1]$, we have the following,
\begin{equation*}
    \sum_{k = 0}^{M-1} \sum_{l \in \mathbb{Z}} \lambda_k q^{M l^2} e^{2\pi \mi l x_k} \int_0^1 e^{2\pi \mi (Ml + k - j) u} du = 0.
\end{equation*}
The integral vanishes unless $Ml + k - j = 0$. Since $0 \leq k, j<M$, this condition requires $l = 0$ and $k = j$, and hence 
\begin{equation*}
    \lambda_j = 0
\end{equation*}
for each $j = 0,\dots,M-1$. In conclusion, the functions $q_k(u)$ are linearly independent.

The proof of $f_j^{(t)}(u)$ is similar. Again, we expand this function by the series definition,
\begin{equation}
    f_j^{(t)}(u) = e^{\pi \mi u (L+2j)} \sum_{k \in \mathbb{Z}} q^{L k^2} e^{2\pi \mi k y_j^{(t)}} e^{2\pi \mi k L u}.
\end{equation}
Suppose that for certain $\mu_j \in \mathbb{C}$ and arbitrary $t = 0,1,2$, there is 
\begin{equation*}
    \sum_{j = 0}^{L-1} \mu_j f_j^{(t)}(u) = 0.
\end{equation*}
Follow the previous procedure, there is 
\begin{equation*}
    \sum_{j = 0}^{L-1} \sum_{k \in \mathbb{Z}} \mu_j q^{L k^2} e^{2\pi \mi k y_j^{(t)}} \int_0^1 e^{2\pi \mi (Lk + j - l) u} du = 0.
\end{equation*}
The integral vanishes unless $Lk + j - l = 0$. Since $0 \leq j, l<L$, this condition requires $k = 0$ and $j = l$. Hence
\begin{equation*}
    \mu_l = 0
\end{equation*}
for each $l = 0,\dots,L-1$. In conclusion, the functions $f_j^{(t)}(u)$ are also linearly independent.

According to the definitions (\ref{eq:definition of Q,T,d,a}) and the expansion of $T_0$ in terms of $\alpha_j$, there is 
\begin{equation}\label{eq:alpha j (t)}
\alpha_j^{(t)}
=e^{\pi \mi (t-1)\eta(M+j)}\alpha_j,
\qquad t=0,1,2.
\end{equation}

Follow the expansion procedure, to calculate the $TQ$-relation, we need to introduce another basis that fits the degree of the $\theta$-function in each term, which is $L+M = 3M$,
\begin{equation}
\Psi_\ell(u)=e^{\pi \mi (\nu_3+2\ell)u}
\theta_3(3Mu+\Delta+\ell\tau\mid3M\tau),
\qquad
\Delta=\frac{3M\eta+\nu_1+\nu_3\tau}{2}, \qquad 0\leq\ell<3M.
\end{equation}
Its Fourier expansion implies
\begin{equation}
\int_0^1
e^{-\pi \mi \nu_3u-2\pi \mi \ell u}\Psi_{\ell'}(u)\,du
=\delta_{\ell\ell'},
\qquad 0\leq\ell,\ell'<3M.
\end{equation}
Thus the set of functions \(\{\Psi_\ell(u)\}\) is linearly independent. In $TQ$-relation, only three types of basis products occur:
\begin{table}[htbp]
\centering
\setlength{\tabcolsep}{12pt}
\begin{tabular}{ccc}
\hline
Term in the $TQ$-relation & Basis product & $(s,t)$ \\
\hline
$T_{1/2}(u)Q(u)$
& $q_k(u)f_j^{(1)}(u)$
& $(0,1)$ \\

$d(u)Q(u+\eta)$
& $q_k(u+\eta)f_j^{(0)}(u)$
& $(1,0)$ \\

$a(u)Q(u-\eta)$
& $q_k(u-\eta)f_j^{(2)}(u)$
& $(-1,2)$ \\
\hline
\end{tabular}
\caption{Basis products for the three terms in the $TQ$-relation.}
\label{tab:TQ-basis-products}
\end{table}

Define \(\mathbf P_{\ell;kj}^{(s,t)}\) as the coefficient of \(\Psi_\ell(u)\) in the product:
\begin{equation}
q_k(u+s\eta)f_j^{(t)}(u)
= \sum_{\ell=0}^{3M-1}
\mathbf{P}_{\ell;kj}^{(s,t)}\Psi_\ell(u), \qquad 0\leq\ell<3M.
\end{equation}
Define $z=e^{2\pi \mi u}$, then only \(e^{-\pi \mi \nu_3u}\Psi_\ell(u)\) contributes to \(z^\ell\) with coefficient \(1\). Hence \(\mathbf{P}_{\ell;kj}^{(s,t)}\) is the coefficient of \(z^\ell\) in \(e^{-\pi \mi \nu_3u} q_k(u+s\eta) f_j^{(t)}(u)\). Define \(\xi_k^{(s)}=x_k+sM\eta\), the multiplication of the defining series gives
\begin{equation}
e^{-\pi \mi \nu_3u}q_k(u+s\eta)f_j^{(t)}(u)=
e^{\pi \mi s\eta(\nu_3+2k)}
\sum_{p,m\in\mathbb Z}
e^{\pi \mi M\tau(p^2+2m^2)
+2\pi \mi \left(p\xi_k^{(s)}+my_j^{(t)}\right)}
z^{k+j+M+M(p+2m)}.
\end{equation}
The power of $z$ is precisely $l$ when
\begin{equation}
p+2m=N_{\ell;kj},
\qquad
N_{\ell;kj}\equiv \frac{\ell-k-j-M}{M}.
\end{equation}
If \(N_{\ell;kj}\notin\mathbb Z\), there is no combination of $p$ and $m$ that satisfies this condition, so
\(\mathbf P_{\ell;kj}^{(s,t)}=0\).
If \(N=N_{\ell;kj}\in\mathbb Z\), each \(m\) determines a unique \(p=N-2m\). Substituting this into the exponent and using $(N-2m)^2+2m^2=N^2-4Nm+6m^2$ reduces the coefficient to
\begin{equation}
\begin{aligned}
\mathbf P_{\ell;kj}^{(s,t)}
&=e^{\pi \mi s\eta(\nu_3+2k)+\pi \mi M\tau N^2
+2\pi \mi N\xi_k^{(s)}}\times\sum_{m\in\mathbb Z}
e^{\pi \mi (6M\tau)m^2
+2\pi \mi m\left(y_j^{(t)}-2\xi_k^{(s)}-2M\tau N\right)}.\\
&=e^{\pi \mi s\eta(\nu_3+2k)+\pi \mi M\tau N^2
+2\pi \mi N\xi_k^{(s)}}\times \theta_3(y_j^{(t)}-2\xi_k^{(s)}-2M\tau N\mid6M\tau).
\end{aligned}
\end{equation}

Finally, substituting the product expansions into the \(TQ\)-relation gives
\begin{equation}
\sum_{\ell=0}^{3M-1}
\left[
\sum_{k=0}^{M-1}\sum_{j=0}^{L-1}
\mathbf{A}_{\ell;kj}c_kt_j
-\sum_{k=0}^{M-1}\mathbf{B}_{\ell;k}c_k
\right]\Psi_\ell(u)=0,
\end{equation}
with
\begin{equation}
\begin{split}
&\mathbf{A}_{l;kj}=\mathbf{P}_{l;kj}^{(0,1)}\,,\\
&\mathbf{B}_{l;k}=\sum_{j=0}^{2M-1}\left(\alpha_j^{(0)}\mathbf{P}_{l;kj}^{(1,0)}+\alpha^{(2)}_j\mathbf{P}_{l;kj}^{(-1,2)}\right) \, .
\end{split}
\end{equation}
Linear independence of \(\Psi_\ell(u)\) sets each bracket to zero, recovering Eq. (\ref{eq:bilinear-TQ}) of the main text.

\section{More details on numerical checks}

\begin{table}[!htbp]
\centering
\small
\setlength{\tabcolsep}{4pt}
\begin{tabular}{r *{4}{rrr} r}
\toprule
& \multicolumn{12}{c}{Sector $(\nu_1,\nu_3)$} & \\
\cmidrule(lr){2-13}
$L$ & \multicolumn{3}{c}{$(0,0)$}
    & \multicolumn{3}{c}{$(0,1)$}
    & \multicolumn{3}{c}{$(1,0)$}
    & \multicolumn{3}{c}{$(1,1)$} & $t_{\max}$ (s) \\
\cmidrule(lr){2-4}\cmidrule(lr){5-7}\cmidrule(lr){8-10}\cmidrule(lr){11-13}
& T & P & U & T & P & U & T & P & U & T & P & U & \\
\midrule
6 & 16 & 16 & 0 & 16 & 16 & 0 & 16 & 16 & 0 & 16 & 16 & 0 & 18.7 \\
8 & 65 & 64 & 1 & 64 & 64 & 0 & 64 & 64 & 0 & 64 & 64 & 0 & 37.4 \\
10 & 257 & 256 & 1 & 257 & 256 & 1 & 257 & 256 & 1 & 257 & 256 & 1 & 55.0 \\
12 & 1032 & 1024 & 8 & 1026 & 1024 & 2 & 1026 & 1024 & 2 & 1026 & 1024 & 2 & 371.4 \\
\bottomrule
\end{tabular}
\caption{The numbers of distinct numerical $TQ$ solutions in all four sectors for $\eta=\sqrt{2}$ and $\tau= \mathrm{i}$. The following acronyms are used in the table: ``T'' for total, ``P'' for physical (i.e.\ passing the spin-1 fusion test), and ``U'' for unphysical (i.e.\ failing fusion). For each $L$, $t_{\max}$ is the longest solving time among the four sectors.}
\label{tab:tq-sqrt2-all-sectors}
\end{table}

We numerically solved both the $TQ$-relation and the $Q$-system (i.e. $TQ$ + fusion relations) for all four sectors $(\nu_1, \nu_3) = (0,0),(0,1),(1,0),(1,1)$, with the results curated in Table~\ref{tab:tq-sqrt2-all-sectors}. 

We find unphysical solutions that satisfy the $TQ$-relation but do not yield solutions to the fusion relation. For system size $L\leq 12$, we find all the $2^{L-2}$- physical solutions in each sectors, cf. Table~\ref{tab:tq-sqrt2-all-sectors}. 
The numerical results support the conjecture that the $Q$-system (i.e. $TQ$ + fusion relations) yields all and only physical solutions for the XYZ spin chain with even length $L$ and generic anisotropy $\eta$. All numerical results were obtained on a laptop with 16 GB memory in less than 7 minutes. 

We solved the $TQ$-relation numerically by expanding \(T_{1/2}(u)\) and \(Q(u)\) in $\theta$-function bases of dimensions \(L\) and \(M=L/2\), respectively, with the prescribed quasi-periodicities in each \((\nu_1,\nu_3)\) sector. After fixing the overall normalization of \(Q\)-function, evaluation at \((L+M)\) spectral points yields an overdetermined bilinear system for \((L+M-1)\) coefficients. The $\theta$-function tables were pre-computed, and random linear combinations of the equations produced a square system, which was solved by homotopy continuation~\cite{BreidingT18}. Finally, for each retained solutions, we solved the transfer matrix fusion relations. The physical solutions yield solutions to the fusion relations, whereas the unphysical ones do not.

After obtaining the $Q$-functions as a sum over the $\theta$-functions, we would like to obtain their zeros (or Bethe roots) in the fundamental domain. This can be done numerically via the Newton's method in the complex plane, where we also checked the multiplicities of the zeros by checking the values of the higher derivatives of the $Q$-functions.

\subsection{Unphysical solutions: solutions with singular roots}

\begin{table}[!ht]
\centering
\small
\begin{tabular}{rcccr}
\toprule
$L$ & $(\nu_1,\nu_3)$ & $m_0$ & $m_{-\eta}$ & Count  \\
\midrule
6 & all four & -- & -- & 0  \\
8 & $(0,0)$ & 2 & 2 & 1  \\
8 & $(0,1),(1,0),(1,1)$ & -- & -- & 0 \\
10 & $(0,0)$ & 2 & 2 & 1  \\
10 & $(0,1)$ & 2 & 2 & 1  \\
10 & $(1,0)$ & 2 & 2 & 1  \\
10 & $(1,1)$ & 2 & 2 & 1  \\
12 & $(0,0)$ & 2 & 2 & 7  \\
12 & $(0,0)$ & 3 & 3 & 1  \\
12 & $(0,1)$ & 2 & 2 & 2  \\
12 & $(1,0)$ & 2 & 2 & 2  \\
12 & $(1,1)$ & 2 & 2 & 2  \\
\bottomrule
\end{tabular}
\caption{Paired-zero orders of distinct fusion-failing $TQ$ solutions for $\eta=\sqrt{2}$ and $\tau= \mathrm{i}$. A dash means that the sector has no unphysical solution.}
\label{tab:unphysical-paired-root-orders}
\end{table}

With the numerical results at hand, we also take a closer look at the structure of the unphysical solutions of the $TQ$-relation. One important feature of the unphysical solutions is that they all have repeated Bethe roots (zeros) at $\{0,-\eta\}$ (up to constant shift depending on notations), known as \emph{exact Bethe string}. This phenomenon has already been observed in the XXX and XXZ cases, where all the unphysical solutions to the $TQ$-relations contain roots at $\{0,-\mathrm{i}\}$ or $\{0,-\eta\}$, respectively~\cite{Avdeev:1985cx, EsslerKorepinSchoutens1992, NepomechieWang2013, Hao:2013jqa, Bajnok_2020}. The numerical results are collected in Table~\ref{tab:unphysical-paired-root-orders}.

We would like to emphasize here that there might be physical solutions contain roots with exact Bethe string, where the number of solutions summarized in Table~\ref{tab:physical-exact-Bethe-string}. The number of physical solutions with exact Bethe string (also known as singular solutions in the literature) seems to not grow exponentially, comparing to the total Hilbert space dimension $2^L$. Meanwhile, we find no repeated roots in all the physical solutions, though there is not any no-go theorem that prevents repeated roots from present in the physical solutions.

\begin{table}[!ht]
\centering
\small
\begin{tabular}{rcccr}
\toprule
$L$ & $(0,0)$ & $(0,1)$ & $(1,0)$ & $(1,1)$  \\
\midrule
6 & 1 & 1 & 1 & 1  \\
8 & 5 & 2 & 2 & 2  \\
10 & 7 & 7 & 7 & 7  \\
12 & 24 & 14 & 14 & 14  \\
\bottomrule
\end{tabular}
\caption{Number of physical solutions with exact Bethe string with various $L$ and sectors $(\nu_1,\nu_3)$.}
\label{tab:physical-exact-Bethe-string}
\end{table}

\section{Wronskian relation and \texorpdfstring{$P$}{P}-function}
\label{app:WBE}
The $TQ$-relation can be regarded as a second-order difference equation for the $Q$-function. Consequently, for each solution $Q(u)$, there exists a dual solution, denoted by $P(u)$. Even when both $Q(u)$ and $T(u)$ are analytic functions, $P(u)$ is in general not entire. A key observation in the XXX and XXZ spin chains is that the $Q$-system, together with the requirement that all $Q$-functions be entire, is equivalent to the requirement that both $Q(u)$ and $P(u)$ be entire functions. In other words, the analyticity of $P(u)$ eliminates unphysical singular solutions from the $TQ$-relation.

In this section, we prove that the same holds for the XYZ spin chain. More specifically, we prove that \emph{(i)} the two solutions $P(u)$ and $Q(u)$ satisfy a Wronskian relation, and \emph{(ii)} $P(u)$ is an entire function provided the $Q$-system proposed in the main text holds. In the companion paper, we will prove that the Wronskian equation yields the expected number of physical solutions and hence establishes completeness.
\subsection{Wronskian relation}
Consider the homogeneous periodic spin-$\frac{1}{2}$ XYZ chain with
\begin{equation}
    L=2n,\quad \text{Im}\tau>0,\quad \Lambda=\mathbb{Z}+\tau\mathbb{Z},\quad k\eta\notin\Lambda\quad(k=1,2,...)\;.
\end{equation}
Here \(\Lambda\) denotes the period lattice for the zeros of the theta functions and the last condition means we restrict our analysis to the generic $\eta$ case, excluding the root-of-unity regime. The $TQ$-relation gives two solutions below, 
\begin{subequations}
    \begin{align}
        T_{1/2}(u) Q(u) &= T_0(u+\tfrac{\eta}{2})Q(u-\eta) + T_0(u-\tfrac{\eta}{2})Q(u+\eta), \\
        T_{1/2}(u) P(u) &= T_0(u+\tfrac{\eta}{2})P(u-\eta) + T_0(u-\tfrac{\eta}{2})P(u+\eta).
    \end{align}\label{eq:TQ and TP}
\end{subequations}
It is natural to assume that $P(u)$ has the quasi-periodicity similar to $Q(u)$ and its quasi-periodic transformations generally contain additional terms proportional to $Q$, \emph{i.e.}, $P(u) \mapsto P(u)+\lambda Q(u)$ with $\lambda$ a constant,
\begin{subequations}
    \begin{align}
        P(u+1) &= (-1)^{v_3} (P(u) + c\,Q(u)),\\
        P(u+\tau) &= (-1)^{v_1} e^{-\pi \mi n(2u+ \eta +\tau)}(P(u)+d\,Q(u))
    \end{align}\label{eq:additive quasi-period P(u)}
\end{subequations}
where $c$ and $d$ are also constants. Below we will construct $P(u)$ explicitly satisfying these quasi-periodic conditions and fix the constants $c$ and $d$. We define the Wronskian $W(u)$ 
\begin{equation}
    W(u) = P(u+\tfrac{\eta}{2}) Q(u-\tfrac{\eta}{2}) - P(u-\tfrac{\eta}{2}) Q(u+\tfrac{\eta}{2}).\label{eq: wronskian W}
\end{equation}
According to $TQ$- and $TP$-relation \eqref{eq:TQ and TP}, we have 
\begin{equation}
    \frac{W(u+\eta/2)}{T_0(u+\eta/2)} = \frac{W(u-\eta/2)}{T_0(u-\eta/2)}.
\end{equation}
Using the quasi-periodicity for $P(u)$ and $Q(u)$, we obtain the quasi-periodicity of $W(u)$,
\begin{equation}
    W(u+1) = W(u), \qquad W(u+\tau) = e^{-2\pi \mi n (2u + \eta + \tau)}W(u).
\end{equation}
Defining $C(u) = W(u)/T_0(u)$ and using properties \eqref{eq:periodicity_of_T0}, we find $C(u)$ has three periods as follows:
\begin{equation}
    C(u+\eta) = C(u), \qquad C(u+1) = C(u), \qquad C(u+\tau) = C(u),
\end{equation}
Because $C(u)$ is holomorphic~\footnote{Suppose $C(u)$ is singular at $u_0$, then $u_0, u_0+\eta, u_0+2\eta, \dots,$ are all singular points of $C(u)$ according to the periodicity. Meanwhile, they are all distinct singular points because of the condition $k\eta \not\in \mathbb{Z} + \tau \mathbb{Z}$. Then we generate infinite singular points by assuming that $C(u)$ is a meromorphic function, but a meromorphic function only possesses finite singular points, which means $C(u)$ is holomorphic.}, it must be a constant according to Liouville's theorem. 
We choose the normalization of $P(u)$ such that the constant $C$ equals 1. Then \eqref{eq: wronskian W} becomes the following Wronskian relation
\begin{equation}
    T_0(u) = P(u+\eta/2)Q(u-\eta/2)-P(u-\eta/2)Q(u+\eta/2).\label{eq:Wronskian with T0}
\end{equation}
In the following, we will construct $P(u)$ explicitly and show that it is an entire function if the $Q$-system in the main text holds.

\subsection{Construction of $P(u)$}
In $TQ$-relation in the main text, we assume that $Q(u)$ and $T_{1/2}(u)$ are both entire. The $Q$-system further requires that $T_1(u)$ defined by
\begin{align}
T_1(u) &= \frac{T_{1/2}(u+\eta/2)T_{1/2}(u-\eta/2)-T_0(u+\eta)T_0(u-\eta)}{T_0(u)}
\label{eq:TQ and fusion}
\end{align}
is also entire. Following~\cite{Bajnok_2020}, we define a function $F(u)$ as
\begin{equation}
F(u) \equiv \frac{T_0(u)}{Q(u+\eta/2)Q(u-\eta/2)} = \frac{P(u+\eta/2)}{Q(u+\eta/2)} - \frac{P(u-\eta/2)}{Q(u-\eta/2)}\;.\label{eq:def F(u)}
\end{equation}
It has  poles at the zeros of $Q(u\pm \eta/2)$. Let us denote the zeros of $Q(u)$ which corresponds to non-singular Bethe roots by $\{u_j\}$. We denote the multiplicity of $u_j$ by $m_j$. The singular Bethe roots are $\{-\eta,0\}$. Consequently. within the fundamental domain $\Lambda$, $F(u)$ has two types of poles
\begin{itemize}
\item $u=u_j\pm\frac{\eta}{2}$,\qquad corresponding to regular Bethe roots;
\item $u=-\frac{3\eta}{2},\pm\frac{\eta}{2}$,\qquad corresponding to singular Bethe roots.
\end{itemize}
Next we will examine the behavior of $F(u)$ around these poles. The $TQ$ and fusion relations \eqref{eq:TQ and fusion} can be written in terms of $F(u)$,
\begin{subequations}
    \begin{align}
        F(u+\eta/2)+F(u-\eta/2) &= \frac{T_{1/2}(u)}{Q(u+\eta)Q(u-\eta)},\label{eq:TQ with F}\\
        F(u+\eta)+F(u)+F(u-\eta) &= \frac{T_1(u)}{Q(u+3\eta/2)Q(u-3\eta/2)}.\label{eq:fusion with F}
    \end{align}
\end{subequations}
For regular Bethe roots $\{u_j\}$, $Q(u_j-\eta) Q(u_j+\eta)$ is always nonzero, implying that the left hand side to be regular around $u = u_j$.This implies that the singular part of the two terms cancel. More explicitly, we can perform Laurent expansion around these points and we must have
\begin{equation}\label{eq:Laurent expansion of F(u)}
    F(u_j-\tfrac{\eta}{2}-z) = \sum_{k = 1}^{m_j} a_{jk} z^{-k} + \text{regular part}, \qquad F(u_j+\tfrac{\eta}{2}-z) = -\sum_{k = 1}^{m_j} a_{jk} z^{-k} + \text{regular part}.
\end{equation}
where 
\begin{equation}\label{eq:definition of a_jk}
a_{jk}=
\frac1{(m_j-k)!}
\left.
\frac{d^{\,m_j-k}}{dv^{\,m_j-k}}
\left[
\frac{\theta_1(v\mid\tau)^L}
{\hat{Q}_j(v)Q(v-\eta)}
\right]\right|_{v=u_j},
\qquad 1\le k\le m_j,
\end{equation}
where $\hat{Q}_j(v)=\frac{Q(v)}{(v-u_j)^{m_j}}$ and $
\hat{Q}_j(u_j)=\frac{Q^{(m_j)}(u_j)}{m_j!}\neq0$. Now we consider equation \eqref{eq:fusion with F} which encodes the information of singular roots for $F(u)$. Evaluate \eqref{eq:def F(u)} at $u=-\eta/2+z$, one finds that $F(-\eta/2)$ has a zero point at $z = 0$ of order $L-2m$. Because $Q(-2\eta) Q(\eta)$ is always nonzero, the right hand side of \eqref{eq:fusion with F} is regular at $u = -\eta/2$. This implies that $F(-3\eta/2-z) + F(\eta/2-z)$ is regular. Suppose that the multiplicity of the singular pair is $m$, we have
\begin{equation}
    F(-3\eta/2-z) = \sum_{k = 1}^m A_{k}z^{-k} + \text{regular part}, \qquad F(\eta/2-z) = -\sum_{k = 1}^m A_{k}z^{-k} + \text{regular part}.
\end{equation}
where we require the singular parts cancel. The coefficients of the singular terms are given by
\begin{equation}
    A_k=\frac{1}{(m-k)!}
\left.
\frac{d^{m-k}}{dv^{m-k}}
\left[
\frac{\theta_1(v\mid\tau)^L}
{\hat Q_-(v)Q(v-\eta)}
\right]\right|_{v=-\eta},
\quad 1\le k\le m,
\end{equation}
where $\hat Q_-(v)=\frac{Q(v)}{(v+\eta)^m}$. Let us define an auxiliary function 
\begin{equation}
    f(u)=\sum_j\sum_{k=1}^{m_j} a_{jk} \frac{(-1)^{k-1}}{(k-1)!}\partial_u^{k-1}\left(\frac{\theta_1^{'}(u-u_j)}{\theta_1(u-u_j)}\right)+\sum_{k=1}^{m} A_{k} \frac{(-1)^{k-1}}{(k-1)!}\partial_u^{k-1}\left(\frac{\theta_1^{'}(u)}{\theta_1(u)}+\frac{\theta_1^{'}(u+\eta)}{\theta_1(u+\eta)}\right)\;,\label{eq:definition of f(u)}
\end{equation}
such that $f(u+\eta/2) - f(u-\eta/2)$ reproduces the principal parts of $F(u)$. Note that $f(u)$ has the following (quasi-)periodicity:
\begin{equation}
    f(u+1) = f(u), \qquad f(u+\tau) - f(u) = -2\pi \mi \left(\sum_j a_{j1} + 2A_1\right).\label{eq:quasi-period f(u)}
\end{equation}
Then $F(u) - f(u+\eta/2) + f(u-\eta/2)$ is both entire and quasi-periodic. According to Liouville's theorem 
, $F(u) - f(u+\eta/2) + f(u-\eta/2)$ is a constant. Denoting the constant by $\alpha \eta$, we have 
\begin{equation}
\label{eq:defS}
    \frac{P(u+\eta/2)}{Q(u+\eta/2)} - f(u+\eta/2) - \alpha(u+\eta/2) = \frac{P(u-\eta/2)}{Q(u-\eta/2)} - f(u-\eta/2) - \alpha(u-\eta/2).
\end{equation}
Let us define
\begin{equation}
    S(u) = \frac{P(u)}{Q(u)} - f(u) - \alpha\,u,
\end{equation}
\eqref{eq:defS} implies that $S(u+\eta) = S(u)$. According to Eqs. \eqref{eq:additive quasi-period P(u)} and \eqref{eq:quasi-period f(u)}, we have 
\begin{subequations}
    \begin{align}
        S(u+1) &= S(u) + c - \alpha,\\
        S(u+\tau) &= S(u) + d - \alpha \tau + 2\pi \mi \left(\sum_j a_{j1} + 2A_1\right).
    \end{align}
\end{subequations}
If we choose $c = \alpha$ and $d = \alpha \tau - 2\pi \mi \left(\sum_j a_{j1} + 2A_1\right)$, then $S(u)$ has three periods with $1, \tau$ and $\eta$. Similarly to $C(u)$, $S(u)$ is also a constant, denoted by $\lambda$. Now we find the explicit form of $P(u)$, which is entire according to the definition of $Q(u)$ and $f(u)$,
\begin{equation}
    P(u) = \alpha u Q(u) + f(u) Q(u) + \lambda Q(u).\label{eq:def P(u)}
\end{equation}
Note that $\alpha$ is unique and can be calculated by choosing an arbitrary $u_0$,
\begin{equation}\label{eq:alpha}
    \alpha = \frac{F(u_0) - f(u_0+\eta/2) + f(u_0-\eta/2)}{\eta}.
\end{equation}
Numerically, we determine $f(u)$ by performing the Laurent expansion of \eqref{eq:def F(u)} after finding all $Q(u)$ corresponding to physical solutions, and $P(u)$ is related to $Q(u)$ according to \eqref{eq:def P(u)}. We will give an example in the end of this section.

%
Using $P(u)$, we can express the transfer matrices as 
\begin{equation}
    T_{1/2}(u) = P(u+\eta) Q(u-\eta) - P(u-\eta) Q(u+\eta),
\end{equation}
and
\begin{equation}
    T_1(u) = P(u+3\eta/2) Q(u-3\eta/2) - P(u-3\eta/2) Q(u+3\eta/2),
\end{equation}
It is clear that of both $P(u)$ and $Q(u)$ are entire, then $T_{1/2}(u)$ and $T_1(u)$ are also entire from the above relations.

\subsection{An explicit example}
We give an explicit example of $P(u)$ with $L=4,\eta=\sqrt{2}-1,\tau=\mi$ in the sector $(\nu_1,\nu_3)=(0,0)$. 
There are four physical solutions of the $Q$-system in this sector. Consider the $Q$-function with zeros
\[
\begin{aligned}
u_1=&0.792893218813452475599155637895
-0.882773170222777793846794184256\,\mi,\\
u_2=&-0.207106781186547524400844362105
-0.117226829777222206153205815744\,\mi,
\end{aligned}
\]
which satisfy the sum rule. We choose a normalization for the $Q$-function such that it takes the form
\[
Q(u)=C e^{2\pi \mi u}\theta_1(u-u_1|\mi)\theta_1(u-u_2|\mi),
\]
with $C\approx0.04502757489420163355+0.16300966266381005423\,\mi$. In this example, there are no singular roots, which means $A_k=0$. The multiplicity for each regular root is $m_j=1$, so (\ref{eq:definition of a_jk}) reduces to
\[
a_j=\frac{\theta_1(u_j| \mathrm{i} )^4}
{Q'(u_j)Q(u_j-\eta)},
\]
Plugging in the values of $u_1$ and $u_2$, we find  $a_1=a_2=-0.0240062223348741219585265042890$. According to the definition of $f(u)$ (\ref{eq:definition of f(u)}), we have
\[
f(u)=a_1\left[
\frac{\theta_1'(u-u_1|\mathrm{i})}{\theta_1(u-u_1|\mathrm{i})}
+\frac{\theta_1'(u-u_2|\mathrm{i})}{\theta_1(u-u_2|\mathrm{i})}
\right]=a_1\left(\frac{Q'(u)}{Q(u)}-2\pi \mi \right).
\]
Putting the expression of $f(u)$ back to \eqref{eq:alpha}, we obtain
\[
\alpha=0.696697275972918762217080593809.
\]
Finally, we numerically find the dual solution of $Q$-function under previous normalization,
\[
\begin{aligned}
P(u)={}&
\left(
0.696697275972918762217080593809\,u
+0.150835543455367509677744970426\,\mi
\right)Q(u)\\
&-0.0240062223348741219585265042890\,Q'(u).
\end{aligned}
\]

\end{document}